# Energy-conditioned generation of Pt surface structures with a crystal diffusion model

Kazuya Miyamoto[1,*], Ibuki Okuda[1], Izumi Takahara[1], and Teruyasu Mizoguchi[1,2,*]

*[1]Department of Materials Engineering, The University of Tokyo, Bunkyo, Tokyo 113-8656, Japan*

*[2]Institute of Industrial Science, The University of Tokyo, Meguro, Tokyo 153-8505, Japan*

*E-mail: miya1216@iis.u-tokyo.ac.jp; teru@iis.u-tokyo.ac.jp

Metal-surface configurations, including metastable ones, govern surface properties, but forward search of defective surfaces is costly. We applied MatterGen, a generative model built for perfect bulk crystals, to vacancies and adatoms on Pt surfaces with two small changes. We built two models conditioned on a single energy scalar. The first, generating a surface fragment with its cell, selected the (111), (100), or (110) facet according to the target. Although trained only on point-defect slabs, it generated a Pt(110) surface matching the (1×3) missing-row reconstruction. It was found by screening, not targeted by the condition, and density functional theory found it more stable than the unreconstructed surface. The second diffuses only near-surface atoms on a fixed bulk, conditioned on the surface energy $\gamma$. After relaxation, it gave a higher near-target fraction than unconditional generation for the two highest of four targets. We report what this approach can and cannot yet do.

## 1. Introduction

The atomic configuration of a metal surface governs surface properties such as catalytic activity and thin-film growth mode. For example, on the (110) faces of face-centered cubic (fcc) metals, clean Pt and Au are known to reconstruct into the (1×2) missing-row type[1–5]. At finite temperature and under reaction conditions, not only the most stable structure but also an ensemble of low-energy metastable states can govern catalytic behavior. This has been discussed for supported clusters and surfaces[6]. Forward screening of bulk crystals is feasible because of symmetry and unit-cell constraints. In defective systems such as surfaces, however, the number of local configurations grows explosively, even for combinations of vacancies and adatoms alone. Forward searches have used evolutionary algorithms[7,8], machine-learning surrogate models[9,10], reinforcement learning[11], and global optimization[12,13] and molecular dynamics[14] with machine-learned interatomic potentials (MLIPs). However, the computational cost of repeating candidate generation and energy evaluation for every system is a barrier. Moreover, these searches mainly aim at the most stable structure. The metastable ensemble above, in contrast, calls for retrieving diverse configurations at a specified energy.

Inverse-design approaches have attracted attention as a way to overcome the limits of forward search in such defective systems. These approaches directly generate structures conditioned on target properties or energies. Crystal generative models based on diffusion[15,16] have recently been developed for bulk crystals[17,18]. Conditional generation that specifies a desired property has also been demonstrated[19–21]. Fine-tuning-free constraint guidance[22] and text-guided conditioning[23] have been proposed. Subsequent benchmarks have compared such generators with established baselines and examined their performance beyond the training distribution[24,25]. Among these, MatterGen[20] is a general-purpose crystal diffusion model pretrained on a large bulk-crystal dataset. It enables property-conditioned generation through adapter-based fine-tuning. Furthermore, a diffusion framework built on the MatterGen architecture has been proposed to generate crystal structures and local electronic descriptors jointly[26]. For surfaces, diffusion models that keep part of the atoms fixed have also been proposed. One example is a surface-specific model that fixes the substrate and searches for low-energy structures with a machine-learned force field of the target system[27]. For interfaces, a diffusion model with a continuously adjustable number of atoms has been used to generate grain-boundary structures[28]. For bulk systems, two approaches have been reported. One is inpainting that completes hydrogen positions around known atomic positions[29]. The other is crystal structure prediction by inpainting only part of the atomic positions within a predefined host[30]. These methods, however, aim mainly at searching for low-energy structures or at geometric completion. Generative models for catalyst surfaces have also been reported, including models that generate slabs together with adsorbates and models that place adsorbates under an energy condition[31,32]. Here, we take a different starting point: a general generative model built for perfect bulk crystals. We use MatterGen[20], which was trained on bulk crystals from the Materials Project[33] and Alexandria[34]. It is openly available and supports property-conditioned fine-tuning. We apply it to vacancies and adatoms on a clean Pt surface, with a target energy as the condition. We make two small changes for surfaces: per-atom labels in the conditioning, and diffusion of only the near-surface atoms on a fixed bulk.

We apply MatterGen to Pt surface systems with two conditional surface generation models. We deliberately excluded reconstruction examples from the training data. This allowed us to test whether structures that match no training structure under a structure-matching criterion still emerge. The fragment-cell model generates a surface fragment (the surface-side atoms of a slab) and the cell simultaneously in a 3×3 cell. It is conditioned on the surface-fragment energy per atom (fragment EPA). It was fine-tuned on point-defect slabs of Pt(111), (100), and (110). The model selected facet-specific cell families (groups of cell shapes, one per facet) according to the target value. It also produced low-energy row-type Pt(110) structures not matched to any training structure. Within a facet, however, the energy did not quantitatively follow the target value. We therefore restricted the facet to Pt(110), fixed the bulk layers, and diffused only the surface coordinates with non-periodic reflection along the surface normal (z). This gave the bulk-fixed model (surface energy $\gamma$ condition, 2×4 cell). We quantitatively evaluated its tracking of the target $\gamma$. We also evaluated its generation of configurations not used in training. These configurations match none in the training split used for parameter updates. They include configurations in the validation and test splits.

# 2. Computational methods

In this study, we constructed two conditional generative models, the fragment-cell model and the bulk-fixed model (Fig. 1). We describe the workflow in four stages, following the left-to-right order of each row in Fig. 1. The stages are construction of the training structure datasets (Sect. 2.1), base model and fine-tuning (Sect. 2.2), conditional structure generation (Sect. 2.3), and evaluation, density functional theory (DFT) verification, and statistical analysis (Sect. 2.4).

## 2.1 Construction of the training structure datasets

The training data for the fragment-cell model consisted of 349 structures ((111)/(100)/(110) = 81/90/178) of Pt(111), (100), and (110) 3×3 seven-layer slabs containing vacancies and adatoms. Each slab had 0–2 vacancies and 0–2 adatoms, and the pristine surface was included. The data contained no reconstruction example. They were split into 277 for parameter updates, 36 for validation, and 36 for testing. Each structure was relaxed with the 45 atoms lowest along the surface normal (the bottom five layers) and the cell fixed, using the MLIP MACE-MH-1 with its head for OMat24[35] data computed with the Perdew–Burke–Ernzerhof (PBE) functional (head=omat_pbe in the released model)[36–38]. MACE-MH-1 is a multi-head model, and the head selects one of its dataset-specific output branches. After relaxation, duplicates were removed with pymatgen's StructureMatcher (Sect. 2.4). The (110) cell was a 3×3 cell (a = 11.93 Å, b = 8.44 Å; 63 atoms in seven layers). The conditioning variable, fragment EPA, is the single-point MLIP energy divided by the atom count. The energy is that of the 16–20 surface-side atoms remaining after removing these fixed atoms from each MLIP-relaxed slab, evaluated in the relaxed cell. The fragment kept the cell of its slab, including the vacuum. Surface energy $\gamma$ is standard for characterizing surface stability. However, the surface fragments handled directly by this model combine an asymmetric upper defective face and an artificial lower cut face. Evaluating $\gamma$ requires slab completion (assembling the fragment onto the lower layers of a reference slab, Sect. 2.3), followed by subtraction of the bottom-face contribution of the asymmetric slab. This makes $\gamma$ difficult to assign uniquely to standalone fragments. We therefore adopted fragment EPA as an operational descriptor. It can be evaluated directly, by exactly the same procedure for both training and generated fragments, without slab completion or reference-slab matching.

The training data for the bulk-fixed model were 1,014 structures (810 used for parameter updates, 102 for validation, 102 for testing). They were obtained by symmetry reduction of the full enumeration of 0–3 vacancies and 0–3 adatoms on a Pt(110) 2×4 cell (a = 7.92 Å, b = 11.19 Å, with 56 atoms in seven layers). Each structure was relaxed with the same MLIP (MACE-MH-1, head=omat_pbe) while fixing the lower four layers (lower 32 atoms). The resulting MLIP-relaxed surface energy $\gamma$, with range 1.82–3.48 $J/m^2$ (median 2.31 $J/m^2$), served as the conditioning variable. This $\gamma$ refers to the upper (defective) face only. It was calculated with Eq. (1).

$$\gamma = \left(E - N\mu\right)/A - \gamma_{bottom} \tag{1}$$

Here, $E$ and $N$ are the total energy and atom count of the slab, $\mu$ is the bulk energy per atom, $A$ is the area of one surface, and $\gamma_{\text{bottom}}$ is the surface energy of the unrelaxed lower face (2.04 $J/m^2$). The data were split per structure after duplicate removal. Because duplicates were judged on the relaxed structures, a few site configurations appear in both the training and test splits.

## 2.2 Base model and fine-tuning

Both models shared the same extended base model. This model modified the original MatterGen[20] only by adding per-atom (site) property conditioning. The extended code is available on GitHub (see Data availability). In both models, each atom carried a binary label, which we call the atom label. In the fragment-cell model, the label separated the top-layer atoms and adatoms from the lower-layer atoms of the fragment. In the bulk-fixed model, it separated the movable upper three layers from the fixed lower four layers. The label was supplied together with the scalar conditioning variable (fragment EPA or $\gamma$) through MatterGen's standard adapter layers during fine-tuning. Fine-tuning started from the pretrained weights of the original MatterGen, and all parameters, including those of the added adapter layers, were updated. Both models were trained for 750 epochs with a learning rate of $1 \times 10^{-4}$ (AdamW, cosine decay to $1 \times 10^{-7}$). For the bulk-fixed model, we used the checkpoint with the lowest validation loss (epoch 664, validation loss 1.92), specified before the generated structures were examined. For the fragment-cell model, we used the checkpoint at epoch 699 of 750 epochs (validation loss 0.25), which had the lowest validation loss. The two models differed, however, in how conditions were dropped during training, as required for the classifier-free guidance in Sect. 2.3. The fragment-cell model was trained with the fragment EPA and the atom label each dropped with a probability of 20%. The bulk-fixed model dropped only $\gamma$ and always kept the atom label. The diffusion design also differed between the two models. The fragment-cell model jointly diffused the cell and the coordinates of the surface fragment (16–20 atoms). The atom count was drawn from the training distribution. The bulk-fixed model fixed the cell and the lower four layers (lower 32 atoms). It diffused only the movable surface-side coordinates via non-periodic reflection diffusion along the surface normal ($z$). A similar idea, fixing the substrate and confining the diffusion along $z$, was used in a surface-specific diffusion model[27].

## 2.3 Conditional structure generation

Conditional generation in both models followed the classifier-free guidance (CFG)[39] mechanism built into the original MatterGen. The guidance strength $w$ is defined as in MatterGen[20]. The unconditional and conditional predictions are mixed with weights $1 - w$ and $w$. Thus $w = 0$ gives unconditional generation, $w = 1$ gives the conditional model itself, and $w > 1$ gives a strengthened conditioning. For the fragment-cell model, conditional generation used $w = 2.0$ for 1,920 structures (15 target fragment EPA values × 128), and unconditional generation (1,024 structures) used $w = 0$. The atom label was kept as a condition in both, the same form as for the bulk-fixed model. Each generated surface fragment was first assigned to one of the three facet-specific cell families from its lattice geometry. It was then aligned to the atomic-layer positions of the top two layers (18 atoms) of the corresponding pristine 3×3 seven-layer slab (reference slab, 63 atoms). Finally, it replaced those top 18 atoms to assemble a seven-layer slab (slab completion). Generated fragments whose atoms could not be aligned to the atomic-layer structure of the reference slab were excluded (17 of 1,920).

For the bulk-fixed model, the target $\gamma$ was set at four levels (L1–L4 = 2.09, 2.30, 2.55, and 2.80 $J/m^2$). L1 was at the 10th percentile, L2 at the 50th percentile, L3 at the mean of the 50th- and 90th-percentile values, and L4 at the 90th percentile of the training $\gamma$ distribution. Below, $t_k$ denotes the target $\gamma$ of level Lk. The CFG guidance strength was $w = 2.0$ for conditioned and $w = 0$ for unconditional generation. The results in the main text use four sets of generated structures. First, generation seed 42 (the random seed of the sampling) gave 128 structures at each level and 64 unconditional structures. This set is used for the generated energy distributions and for the matching against the training data. Second, generation seeds 43 and 44 repeated the first set with different generation seeds. The 50 structures for the DFT check in Sect. 2.4 were drawn from seed 43. Third, L3, L4, and unconditional generation were run separately with 128 structures each per seed, for ten generation seeds (45–54, 3,840 structures), to evaluate configurations not used in training. Fourth, two additional models trained with different training seeds (43 and 44) were each sampled with generation seed 42 under the same conditions as the first set to check reproducibility. They were not used to estimate training-run variation. Counts for each seed are given in Table S1 in the supplementary data.

## 2.4 Evaluation, DFT verification, and statistical analysis

Initial evaluation of the generated structures used the same MLIP (MACE-MH-1, head=omat_pbe). For the fragment-cell model, the fragment EPA of each as-generated fragment was computed by the same MLIP single-point calculation as the training labels. This was done to examine target tracking (Fig. S1 in the supplementary data). The completed slabs were MLIP-relaxed to evaluate the relative surface energy $\Delta\gamma$ with respect to the pristine surface (defined in the next paragraph). Membership in the 349 training structures, with all splits combined, was judged on the relaxed surface-side atoms with pymatgen's StructureMatcher (lattice-length tolerance ltol = 0.2, site tolerance stol = 0.025, angle tolerance 5°), with no cell scaling, primitive-cell reduction, or supercell search. For the bulk-fixed model, we evaluated the as-generated single-point MLIP $\gamma$ (pre-relaxation $\gamma$, $\gamma_{pre}$) and the MLIP-relaxed $\gamma$ ($\gamma_{post}$). We used $\gamma_{pre}$ primarily for target tracking and $\gamma_{post}$ secondarily for the in-window judgment. Structures with $\gamma_{post}$ inside the target window (within ±0.10 $J/m^2$ of the target $\gamma$) were counted as in-window hits.

To check whether the MLIP values and orderings of $\Delta\gamma$ and $\gamma$ hold in more accurate first-principles calculations, selected structures were verified by DFT. DFT calculations used the Vienna Ab initio Simulation Package (VASP) 6.4.2[40,41] with projector augmented-wave potentials[42,43] and the PBE functional[44]. The settings were a 450 eV cutoff, first-order Methfessel–Paxton smearing of 0.2 eV, and no spin polarization. The convergence thresholds were $10^{-6}$ eV and 0.02 eV/Å, and Γ-centered k-meshes of 5×7×1 (3×3) and 5×4×1 (2×4) were used. Because the VASP input (INCAR) settings differ between the two series (Table S2), DFT values are compared only within a series. The vacuum layer was at least 20 Å, and the lower five layers (45 atoms) (3×3) or the lower 32 atoms (2×4) were fixed as in the MLIP calculations. We relaxed the pristine slab, the most stable generated structure, and the idealized (1×3) structure again with a dipole correction along the surface normal. $\Delta\gamma$ changed by only $-2.1 \times 10^{-6}$ $J/m^2$ for the generated structure and $+6.8 \times 10^{-6}$ $J/m^2$ for the (1×3) structure. Because these changes were negligible, no dipole correction was used. MLIP-relaxed structures were further relaxed by DFT. Because the slabs are asymmetric, results are reported as $\Delta\gamma_{DFT}$ relative to the pristine slab under the same constraints. $\Delta\gamma$ is defined by Eq. (2).

$$\Delta\gamma = \left[E - E_{ref} - \left(N - N_{ref}\right)\mu\right]/A \tag{2}$$

Here, $E$ and $N$ are the total energy and atom count of the target slab. $E_{ref}$ and $N_{ref}$ are those of the pristine reference slab. $\mu$ is the energy per atom of bulk fcc Pt, obtained from a Birch–Murnaghan fit to seven bulk points for 3×3 and from one bulk calculation at the MLIP lattice constant for 2×4. $A$ is the area of one surface. Compensating for the difference in atom count with the bulk energy per atom $\mu$ follows the standard definition of surface energy[45]. An error in the bulk energy introduces an error in the surface energy that grows with slab thickness[46,47]. Therefore, each $\Delta\gamma_{MLIP}$ or $\Delta\gamma_{DFT}$ ($\Delta\gamma$ obtained with MLIP or DFT) was evaluated solely from $E$, $E_{ref}$, and $\mu$ computed within the same method. The DFT target was $\delta_k$ (Eq. (3)), the target $t_k$ expressed relative to the pristine surface. Here, $\gamma_{clean}^{MLIP}$ is the MLIP $\gamma$ of the pristine surface (1.89 $J/m^2$).

$$\delta_k = t_k - \gamma_{clean}^{MLIP} \tag{3}$$

A structure was counted inside the reference-aligned DFT window when Eq. (4) was satisfied with $\varepsilon_{DFT} = 0.10$ $J/m^2$.

$$\left|\Delta\gamma_{DFT} - \delta_k\right| \leq \varepsilon_{DFT} \tag{4}$$

For the DFT verification of the bulk-fixed model, 50 structures were selected irrespective of $\gamma$ across the five conditions L1 to L4 and unconditional (10 per condition). We took the lowest generation indices that passed the post-MLIP geometry check. This check rejects structures with too-short interatomic distances, an unconverged relaxation, or movable atoms below the fixed layers. For the four conditioned arms (the sets of structures generated under each condition), these were indices at which all four passed. For structures that did not coincide with training configurations, five per arm (15 in total) were taken from those inside the MLIP window of L3, L4, and the unconditional arm. They were taken from ten generation seeds (45–54, 3,840 structures), in order of generation seed and then generation index. In each arm, up to three unenumerated configurations were taken first (those outside the full enumeration of vacancy and adatom configurations in Sect. 2.1). Up to two configurations in the validation or test split were then added. Unconditional structures were judged against the window of L3 or L4, with four in the L3 window and one in the L4 window.

The statistical analysis centers on the difference in the in-window fraction between conditioned and unconditional generation (conditioned minus unconditional). Its 95% confidence interval (CI) was obtained with Newcombe's method that combines the Wilson score intervals[48] of the two proportions[49]. Hereafter, a difference is given as its estimate followed by the 95% CI in brackets, [lower, upper]. For the ten generation seeds (45–54, 3,840 structures), the difference was computed per seed and averaged. The 95% CI of the mean was obtained by a bootstrap that resamples seeds while keeping the conditioned and unconditional structures of each seed together (10,000 resamples). Decision thresholds were fixed before these seeds were generated. CIs of the Spearman rank correlation coefficient $\rho$ were also obtained by bootstrap. Model settings are included in the data record, and the code is available on GitHub (see Data availability).

# 3. Results and discussion

## 3.1 Fragment-cell model: facet selection by the fragment EPA condition and emergence of low-energy structures not matched to the training data

### 3.1.1 Selection among facet-specific cell families and the limit of within-facet tracking

We evaluate the fragment-cell model by two criteria. The first is whether the majority facet-specific cell family of the generated structures changes with the target fragment EPA (Sect. 3.1.1). The second is whether low-energy structures that match no training structure appear (Sect. 3.1.2). This is examined on Pt(110), whose reconstruction is known. In the fragment-cell model (Fig. 1(a)), the majority facet-specific cell family switched in the order (111) → (100) → (110) as the target fragment EPA increased over 15 values from

−5.7 to −4.3 eV/atom in steps of 0.1 eV/atom (Fig. 2). For targets outside the switching range (−5.2 to −4.9 eV/atom), a single facet family accounted for at least 123 of 128. At the three targets within this range where no family reached this count, a clear majority remained: (111) (111 of 128), (100) (121 of 128), and (110) (112 of 128). At the remaining target in the range, all structures were (100). Because the cell shape does not change on relaxation, this selection is fixed at the as-generated stage. In unconditional generation, 651 of 1,024 adopted (110). Two further models trained with different seeds also showed a majority facet at all 15 targets (15/15 and 15/15). The smallest majority counts were 116 of 128 and 97 of 128. This confirms the reproducibility of the facet selection. This result indicates that the fine-tuned model has learned the correspondence between the fragment EPA value and the facet-specific cell family. A single scalar condition can therefore select the broad type (facet) of the generated structures.

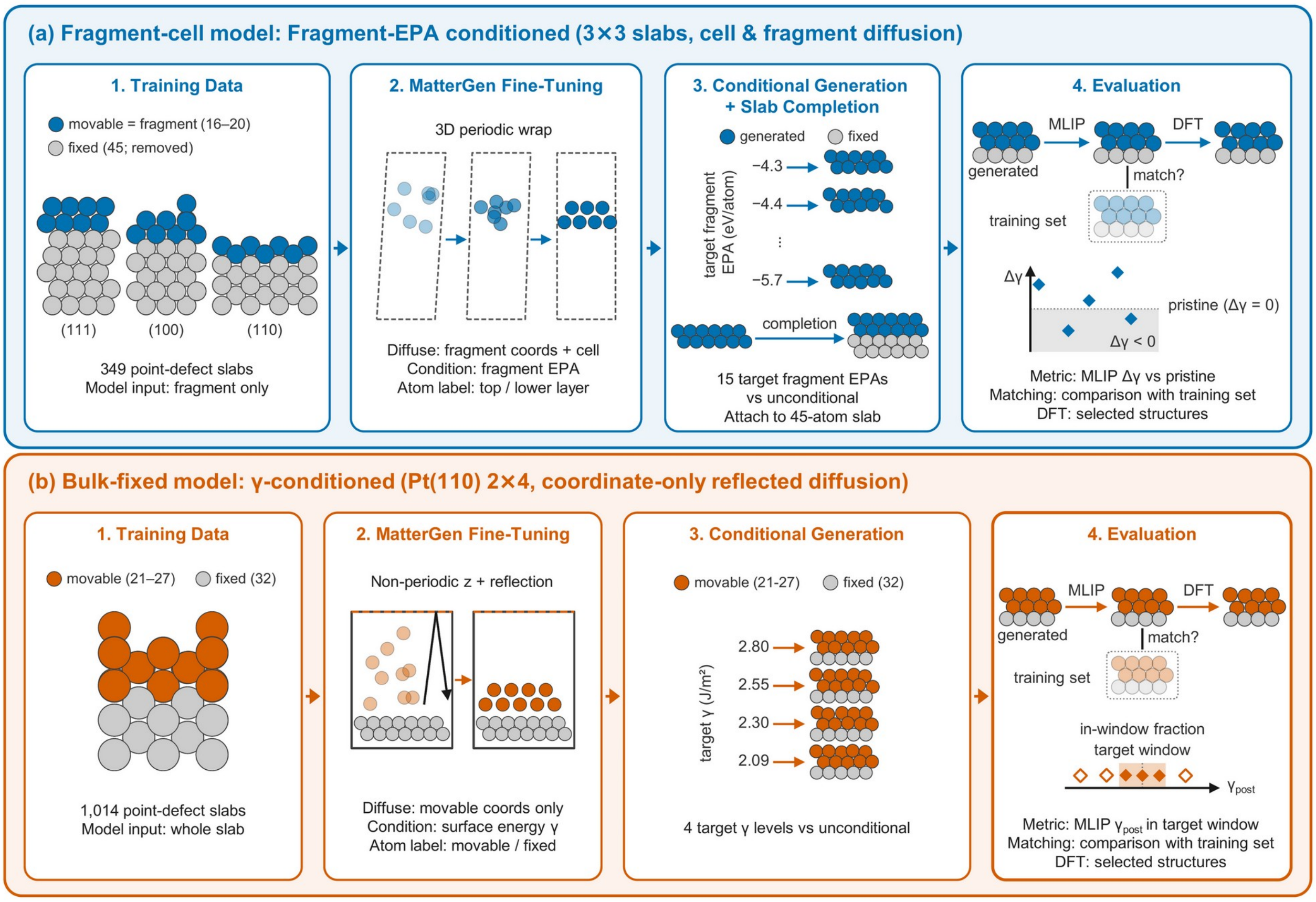

**Fig. 1.** Overview of the two conditional generation models. Each row shows, from left, the training data, fine-tuning of MatterGen, conditional generation, and evaluation. (a) The fragment-cell model is conditioned on the fragment EPA (energy per atom of the surface fragment) and generates a surface fragment. The fragment is then completed onto the lower layers of a pristine reference slab. (b) The bulk-fixed model is conditioned on the surface energy $\gamma$ and generates only the movable atoms of a Pt(110) 2×4 slab with fixed lower layers. The evaluation metric is the change in surface energy $\Delta\gamma$ relative to the pristine slab for (a). For (b), it is the fraction of structures whose $\gamma$ after

relaxation with a machine-learned interatomic potential (MLIP) lies within the target window. Details are given in Sect. 2.

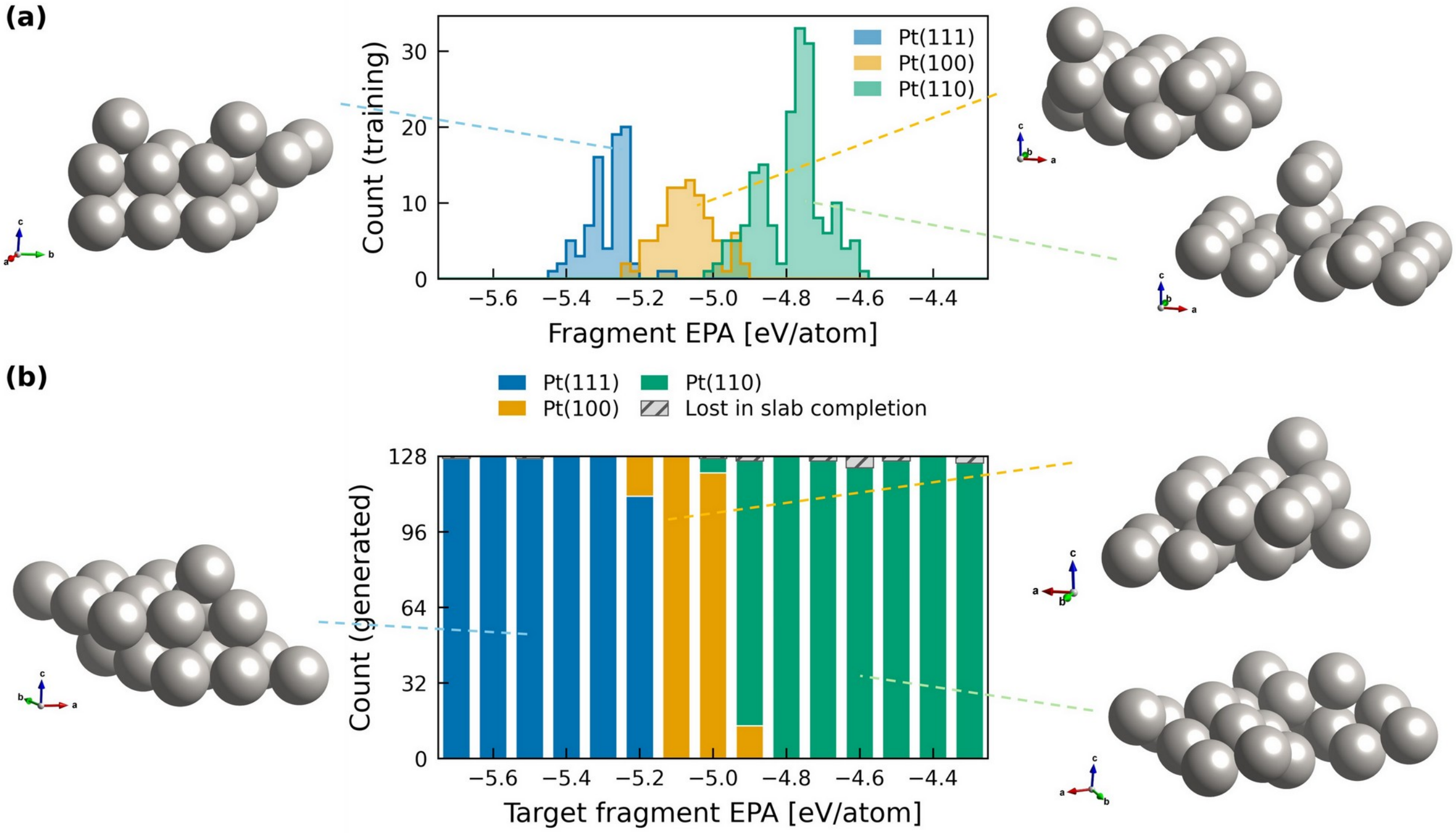

**Fig. 2.** Selection among facet-specific cell families (groups of cell shapes, one per facet) by the fragment EPA condition. Fragment EPA is the energy per atom of the surface fragment, the surface-side atoms of a slab. (a) Fragment EPA distribution of the training data by facet. (b) Facet composition of the 128 structures generated at each of the 15 target fragment EPA values. The horizontal axis is shared with (a). Hatched gray marks structures that could not be slab-completed (17 of 1,920). Beside (a) and (b) are representative training (a) and generated (b) structures for each facet, shown as perspective views of their surface fragments drawn with VESTA[50].

Quantitative tracking of the energy within a given facet was not obtained (Sect. S2 and Fig. S1 in the supplementary data). One likely reason is that most of the variation in fragment EPA in the training data comes from differences between facets. Differences between facets account for 88% of the variance of the fragment EPA of the training structures. The within-facet standard deviation (0.06–0.09 eV/atom) is about one third of the difference between the means of adjacent facets (0.21 and 0.29 eV/atom). The model can therefore be interpreted as having learned the fragment EPA mainly as a cue to distinguish facets. Furthermore, the within-facet fragment EPA becomes nearly constant after relaxation (Sect. S2). The small differences remaining at generation are therefore also pulled to nearby minima by relaxation. We also examined whether low-energy structures within a facet increase. For this, we used the fraction of structures with $\gamma$ below that of the pristine surface among all requested structures. Conditional generation did not raise this fraction above that in unconditional generation. Among the MLIP-relaxed training structures, those with $\gamma$ below that of the pristine surface numbered 0 of 81 for (111), 0 of 90 for (100), and 2 of 178 for (110). This comparison was therefore made on Pt(110), whose training data contain such structures. On Pt(110), the fraction was 26/1,920 (1.4%) with the condition and 19/1,024 (1.9%) without it (one-sided Fisher exact test, $p = 0.886$). Relative to the structures assigned to Pt(110), the fractions were 2.97% (26/874) with the condition and 2.92% (19/651) without it.

### 3.1.2 Low-$\gamma$ Pt(110) structures not matched to the training structures and the step to the bulk-fixed model

Because the training data also contain such structures, the conditionally generated structures with $\gamma$ below that of the pristine surface, 26/1,920 (1.4%), may include reproductions of training structures. Indeed, 11 of the 26 matched one of the training structures with $\gamma$ below that of the pristine surface. The remaining 15 (four distinct structures after removing duplicates), however, matched none of the 349 training structures (Fig. 3). Of these four distinct structures, three were each generated from three different targets. Configurations not found in the training data converged to a few kinds and appeared repeatedly. We therefore examined these low-$\gamma$ Pt(110) structures not found in the training data by DFT. We used two criteria: no match to any training structure and a $\Delta\gamma_{DFT}$ below that of the pristine surface. The well-known (1×2) missing-row reconstruction of Pt(110)[1,2] cannot appear among the products of this model. Its period does not fit in the 3×3 cell. Pt(110), however, also exhibits a (1×3) missing-row reconstruction[2], whose period does fit in the 3×3 cell.

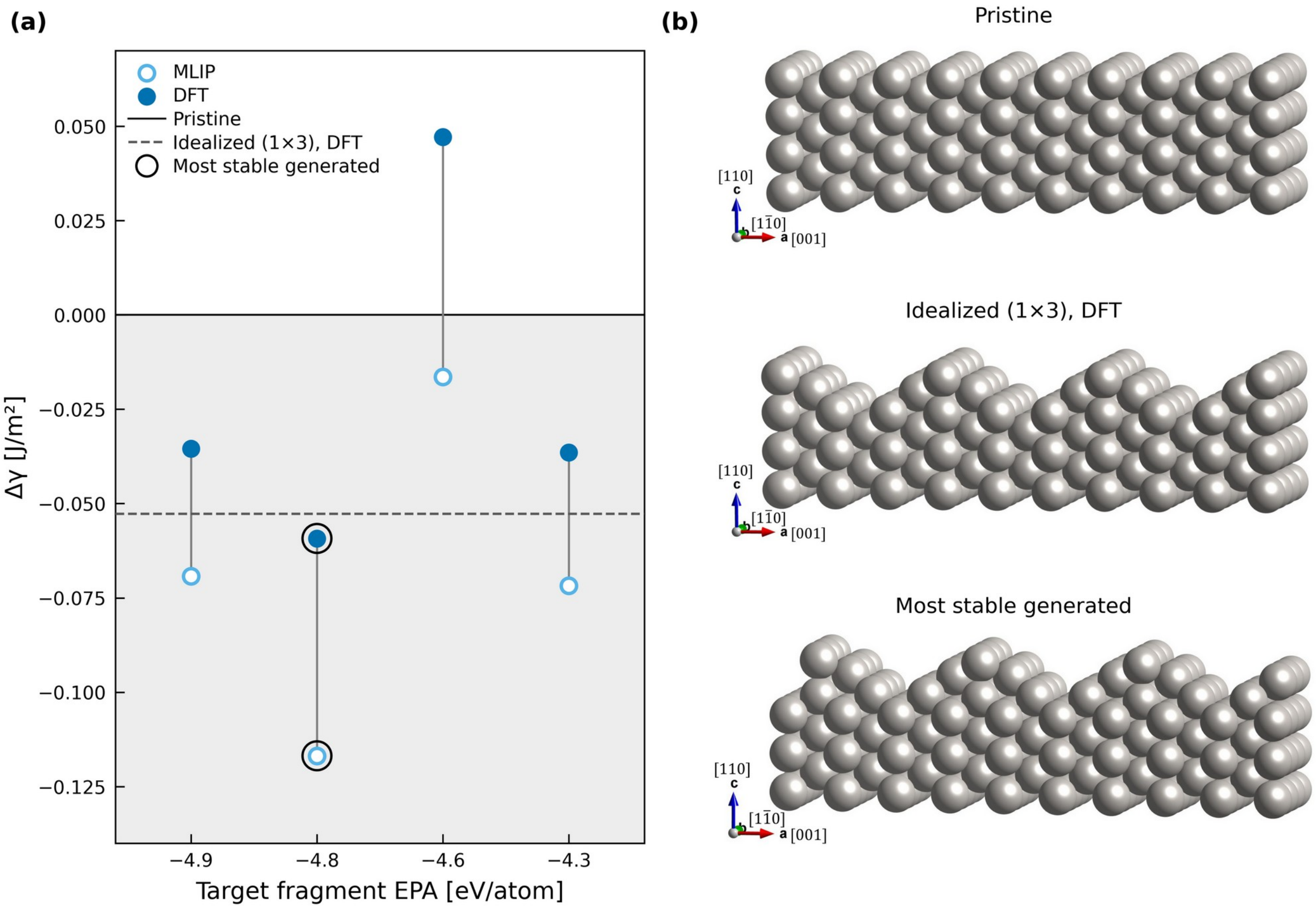

**Fig. 3.** Low-energy Pt(110) structures not matched to the training structures. (a) Four representative candidates obtained by conditioned generation (Table S3 in the supplementary data). Open circles are $\Delta\gamma$ after relaxation with a machine-learned interatomic potential ($\Delta\gamma_{MLIP}$), and filled circles are $\Delta\gamma$ after relaxation by density functional theory ($\Delta\gamma_{DFT}$). The horizontal axis is the target fragment EPA, and vertical lines connect the same structure. Black rings mark the most stable generated structure, at both its $\Delta\gamma_{MLIP}$ and $\Delta\gamma_{DFT}$. The solid line at $\Delta\gamma = 0$ is the pristine surface, and the gray band marks the region below it. The dashed line marks the $\Delta\gamma_{DFT}$ of the idealized (1×3) structure. (b) Perspective views of the three structures in the legend of (a), all after DFT relaxation. From top to bottom, they are pristine Pt(110), the idealized (1×3) missing-row structure, and the most stable generated structure. The views are drawn with VESTA[50], with three periods along [001].

We therefore used the idealized (1×3) missing-row structure as a reference low-energy structure not found in the training data. We also checked whether the same structure appears among the products. Four candidates were selected in ascending order of $\Delta\gamma_{MLIP}$ from the conditioned structures (ranked 1 to 4), taking one representative of each of the four distinct structures. Of these four candidates, three showed a $\Delta\gamma_{DFT}$ below the pristine surface after relaxation. The $\Delta\gamma_{DFT}$ of the most stable structure (fragment EPA after MLIP relaxation, −4.71 eV/atom) reached −0.059 $J/m^2$ (Fig. 3(a) and Table S3 in the supplementary data). The two additional training seeds also gave low-$\gamma$ structures not seen in training at the MLIP level (25 of 1,920 requests and 16 of 1,920 requests). Their top three each (six in total) showed negative $\Delta\gamma$ for all of them after DFT relaxation (−0.059 to −0.033 $J/m^2$).

As shown in Fig. 3(b), the most stable generated structure has the same surface as the (1×3) missing-row structure. The (1×3) missing-row structure has been observed on Pt(110)[2] and predicted by calculation to form spontaneously[51]. Compared with the idealized (1×3) structure in the same 3×3 cell under the same DFT conditions, the atomic positions differ by at most 0.11 Å (Sect. S4 in the supplementary data). Viewed from the pristine slab, this structure places one row along [1-10] on top of the outermost layer and removes one row of that layer. This differs from the point-defect configurations contained in the training data. A model trained without any reconstruction example generated the same surface as the (1×3) reconstruction. This structure corresponds to three vacancies and three adatoms, each forming a whole row, whereas each training slab contained 0–2 vacancies and 0–2 adatoms. It also agrees with a reconstruction observed in experiments. The (1×3) reconstruction is the only missing-row period that fits in the 3×3 cell. This structure, however, was selected with the MLIP from many generated structures. Its fraction was not raised by the condition (Sect. 3.1.1). No structure matching it was found among the 1,024 structures from unconditional generation. The low-$\gamma$ structures were thus obtained not by targeting through the condition but by combining generation with MLIP screening. Moreover, because $\gamma$ cannot be assigned uniquely to a fragment alone (Sect. 2.1), the fragment EPA condition cannot target $\gamma$ itself. In the next section, we therefore restrict the facet to Pt(110) and fix the bulk layers. We then examine whether the generative distribution shifts toward the target $\gamma$ when $\gamma$ is given directly as the condition.

## 3.2 Bulk-fixed model: target tracking under $\gamma$ conditioning and the effect of structural relaxation

For the bulk-fixed model, we evaluate whether the $\gamma$ condition shifts the generated distribution toward the target. We used four target $\gamma$ values (L1–L4 = 2.09, 2.30, 2.55, and 2.80 $J/m^2$), set from the 10th to the 90th percentile of the training distribution. We use two measures. One is the order of the as-generated $\gamma$ against the target. The other is the in-window fraction after MLIP relaxation relative to unconditional generation. Fig. 4 shows the distributions for unconditional and conditional generation (L1 to L4), alongside the training distribution. They are separated into the as-generated structures (pre-relaxation $\gamma_{pre}$) and the MLIP-relaxed structures ($\gamma_{post}$).

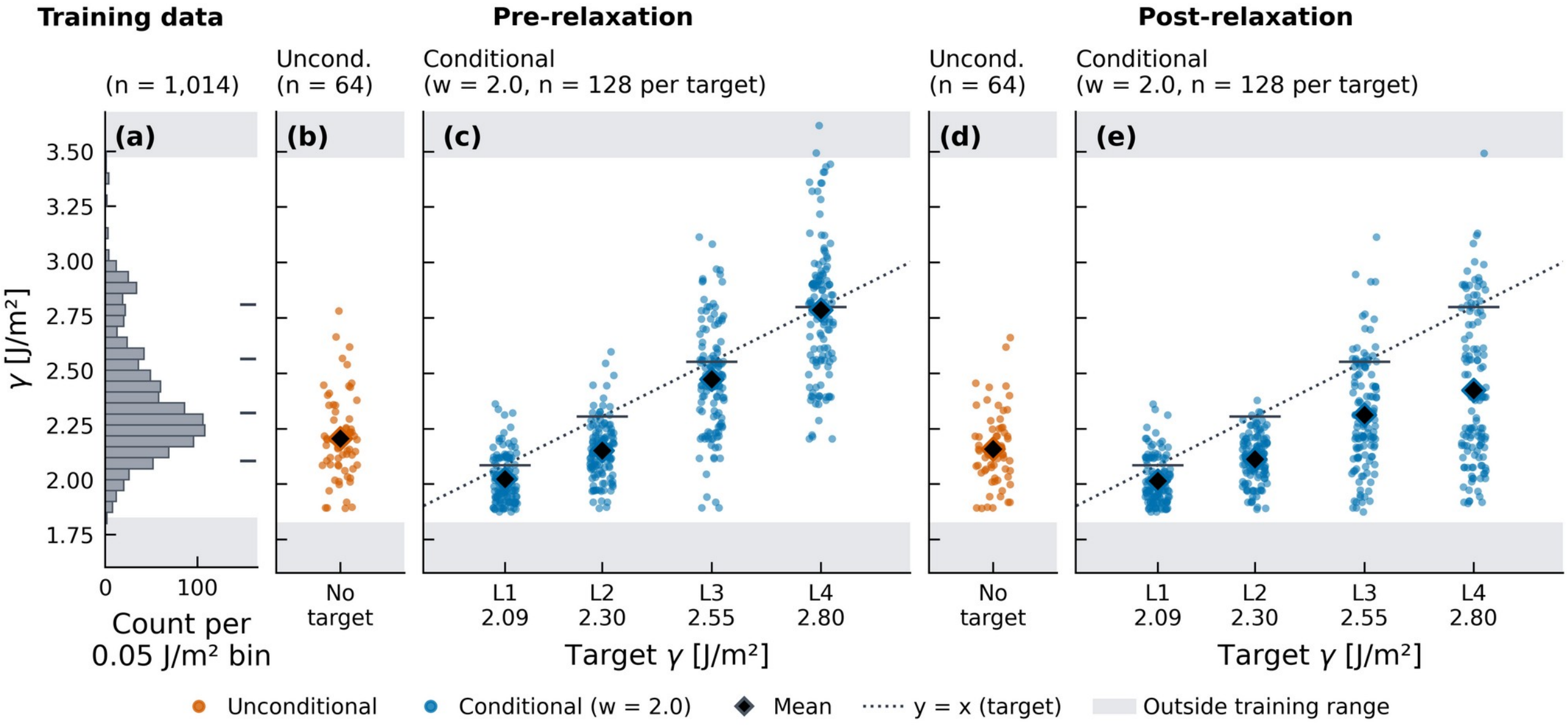

**Fig. 4.** Generated energy distributions of the bulk-fixed model, in terms of the surface energy $\gamma$. The bulk-fixed model fixes the cell and the lower layers and diffuses only the surface-side coordinates. Panels (b) and (c) show the as-generated structures (pre-relaxation $\gamma_{pre}$). Panels (d) and (e) show the structures relaxed with a machine-learned interatomic potential (MLIP), whose surface energy is $\gamma_{post}$. (a) Distribution of $\gamma$ in the training data, with bin width 0.05 $J/m^2$. The short horizontal lines at the right mark the target values. (b), (d) Unconditional generation (guidance strength $w = 0$, 64 structures). (c), (e) Conditional generation ($w = 2.0$, 128 structures per target at the four target $\gamma$ values: L1–L4 = 2.09, 2.30, 2.55, and 2.80 $J/m^2$). Diamonds mark the mean and the dotted line is the $y = x$ reference (target). Gray bands lie outside the training range of 1.82–3.48 $J/m^2$ (median 2.31 $J/m^2$).

Looking first at the pre-relaxation values (Fig. 4(b) and (c)), the as-generated surface energy increases monotonically with the target value. Within the support of the training distribution, the order of the target $\gamma$ was reflected in the as-generated structures.

On the other hand, after MLIP relaxation (Fig. 4(d) and (e)), the whole distribution shifts toward lower energy. The higher the $\gamma$, the more the structures move to lower minima on relaxation. Even so, at L3 and L4, the fraction of structures within the target window (±0.10 $J/m^2$) significantly exceeded that of unconditional generation. For reference, the post-relaxation median of unconditional generation was 2.14 $J/m^2$. The differences for one generation seed, with 128 conditioned and 64 unconditional structures, were +0.180 [0.082, 0.261] at L3 and +0.164 [0.086, 0.238] at L4. The lower CI bounds of both exceed 0. More generation seeds are evaluated below. At L1 and L2, at or below the training median, the unconditional distribution itself overlaps the neighborhood of the target window. No difference due to the condition was therefore detected (−0.031 [−0.177, 0.115] at L1 and −0.086 [−0.220, 0.037] at L2). In the two additional models with different training seeds, the L4 difference was above 0 in both (+0.141 [0.065, 0.211] for training seed 43 and +0.203 [0.120, 0.281] for training seed 44). The L3 difference was above 0 for training seed 44 (+0.203 [0.087, 0.298]). For training seed 43, it was +0.047 [−0.070, 0.143], and the unconditional side was high at 8 of 64. Per-seed counts and the window-width sensitivity are in Tables S1 and S4 in the supplementary data.

The fragment-cell model did not follow the energy within a single facet (Sect. 3.1.1). In contrast, the bulk-fixed model followed the target energy to some extent, as shown above. The two models also differ in the condition variable, the cell, and the diffused coordinates. The amount of training data differs as well. The bulk-fixed model had 1,014 training structures, and the fragment-cell model had 349 training structures. Restricting the training data to the single Pt(110) facet removed the large variation due to facet differences. This may have allowed the condition to act as a cue for energy differences within a facet, but its effect cannot be separated from the other differences. This result shows that, within the training range, specifying the surface energy shifts the generated distribution toward the target. At high $\gamma$, where training structures are sparse, however, relaxation shifts the distribution toward lower energies. Obtaining structures close to the target therefore requires selecting candidates together with post-relaxation evaluation.

### 3.3 Generation of configurations not used in training

To examine whether the structures inside the target windows at L3 and L4 amount to mere memorization of the training data, we matched the surface-site occupancy configurations of the generated structures. At these levels, the in-window fraction exceeded that of unconditional generation (Sect. 3.2). For structures that can be assigned to the site lattice, matching surface-site occupancies classifies defect configurations independently of relaxation displacements, because the 2×4 cell has a fixed lattice. Structures inside the window that could not be assigned to the site lattice were handled differently. For these structures only, we used StructureMatcher (ltol = 0.2, stol = 0.025, angle tolerance 5°) against the training structures with the same number of atoms, instead of the site-occupancy matching. Hereafter, configurations in the training split used for parameter updates (Sect. 2.1) are called training configurations. All others are called configurations not used in training. The matching procedure is described in Sect. S6 and Fig. S2, and the counts per arm are given in Table S5 in the supplementary data. In all conditions of the generation seed used for Fig. 4, 404 of 576 (70.1%) coincided with training configurations. For the high-$\gamma$ target levels L3 and L4 (2.55 and 2.80 $J/m^2$), the in-window fractions were compared on ten generation seeds (45–54, 3,840 structures), generated separately from Fig. 4. The difference in the fraction of all in-window structures (conditioned minus

unconditional) was +0.150 [0.130, 0.170] at L3 with 22.2% vs 7.2% (284/1,280 vs 92/1,280), and +0.165 [0.145, 0.188] at L4 with 18.0% vs 1.5% (230/1,280 vs 19/1,280). It was positive in all ten seeds. Counting only the in-window structures that did not coincide with training configurations, with all generated structures as the denominator, the difference was still clearly positive. It was +0.048 [0.028, 0.066] at L3 with 8.4% vs 3.5% (107/1,280 vs 45/1,280), and +0.053 [0.038, 0.070] at L4 with 5.7% vs 0.4% (73/1,280 vs 5/1,280) (see Fig. 5 for the breakdown of in-window structures). These values account for 0.32 [0.20, 0.43] and 0.32 [0.24, 0.39] of the overall difference, respectively.

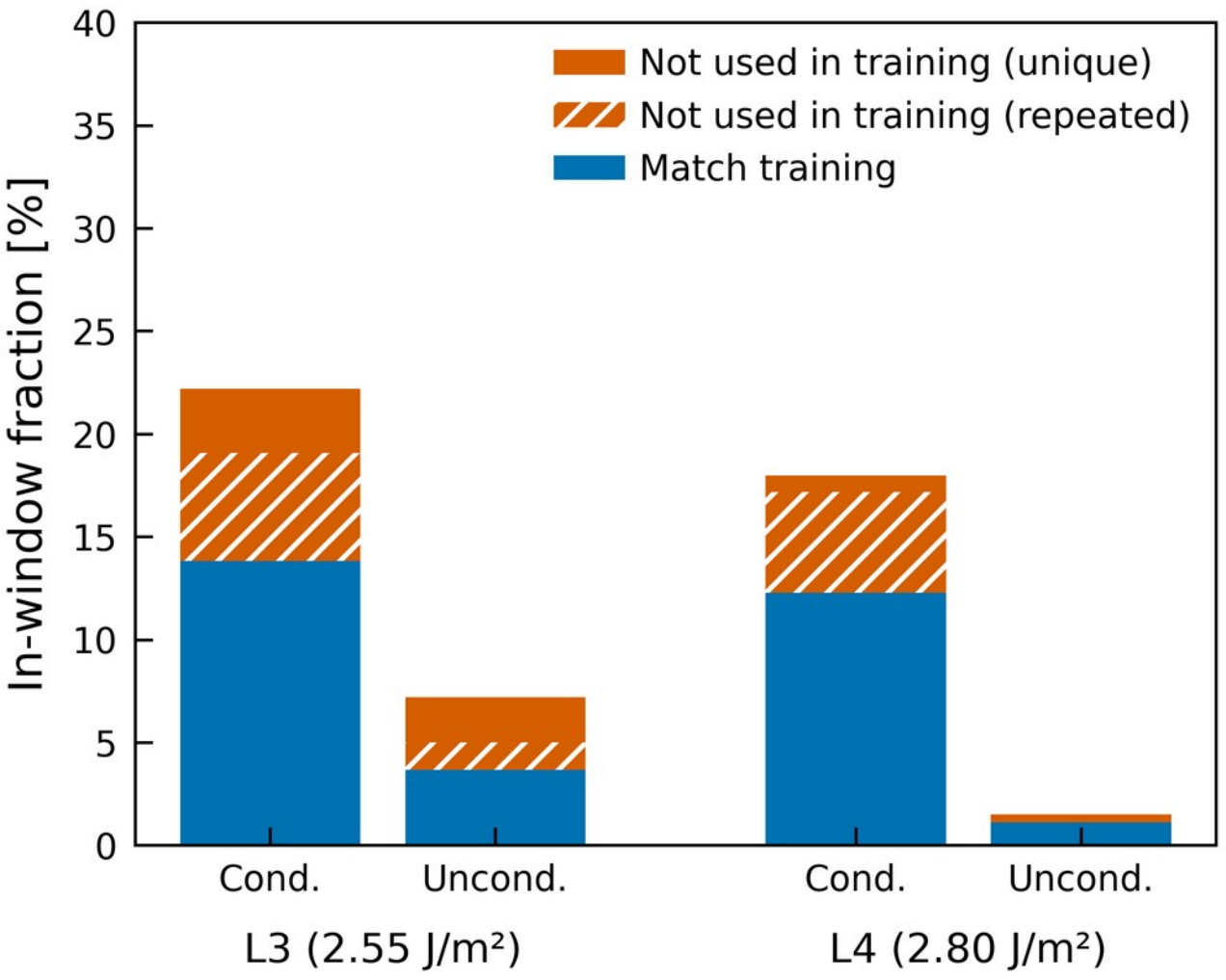

**Fig. 5.** Retrieval of configurations not used in training. For the windows of the target levels L3 and L4 of the surface energy $\gamma$ (within ±0.10 $J/m^2$ of the target), the bars show the fraction of structures whose $\gamma$ after relaxation lies in the window. The fraction is relative to all structures over the ten generation seeds. Bars are shown for conditioned and unconditional generation. Each bar is stacked into configurations matching the training split and configurations not used in training. Structures that could not be assigned to the site lattice were classified by StructureMatcher against the training structures (Fig. S2 in the supplementary data). Configurations not used in training are divided into those appearing more than once in the same bar (hatched) and those appearing only once (solid).

We therefore interpret the bulk-fixed model as retrieving configurations that fit the target energy window. These configurations come from the defect configurations of the training distribution and its surroundings, including configurations not used in training. This is also consistent with the contrast with the low-$\gamma$ side at L1 and L2. It is also consistent with the bulk-crystal report that CFG shifts the generated distribution only partially toward the target when the fine-tuning data contain few structures near the target[52].

## 3.4 Validity of the MLIP-based evaluation

Finally, because all evaluations in this work rest on the MLIP $\gamma$, we check their validity with DFT. We use two checks. One is the rank agreement between $\Delta\gamma_{MLIP}$ and $\Delta\gamma_{DFT}$. The other is whether structures inside the MLIP window remain inside the reference-aligned DFT window after DFT relaxation. We relaxed 50 generated structures of the bulk-fixed model by DFT. They had been selected without reference to $\gamma$ (10 per condition). The rank correlation between $\Delta\gamma_{\mathrm{MLIP}}$ (after MLIP relaxation) and $\Delta\gamma_{\mathrm{DFT}}$, pooled over all generation conditions, was high, $\rho = 0.900$ [0.694, 0.997] (Fig. 6). However, for the structures from the four conditioned levels (L1 to L4), the rank correlation between the target level and $\Delta\gamma_{\mathrm{DFT}}$ was $\rho = 0.207$ [−0.141, 0.533] ($n = 40$), with an interval that includes zero. DFT therefore did not confirm the ordering in which a higher target level gives a larger $\Delta\gamma_{\mathrm{DFT}}$. On the other hand, we examined whether the in-window judgment by MLIP holds in DFT. For this, five per arm (15 in total) selected from the generated structures of L3, L4, and unconditional generation were relaxed by DFT. These structures were inside the MLIP window and did not coincide with training configurations. After DFT relaxation, 9 of 15 remained inside the reference-aligned DFT window. The rest moved below the window on DFT relaxation, except for one unconverged structure in L4, which was counted as outside the window.

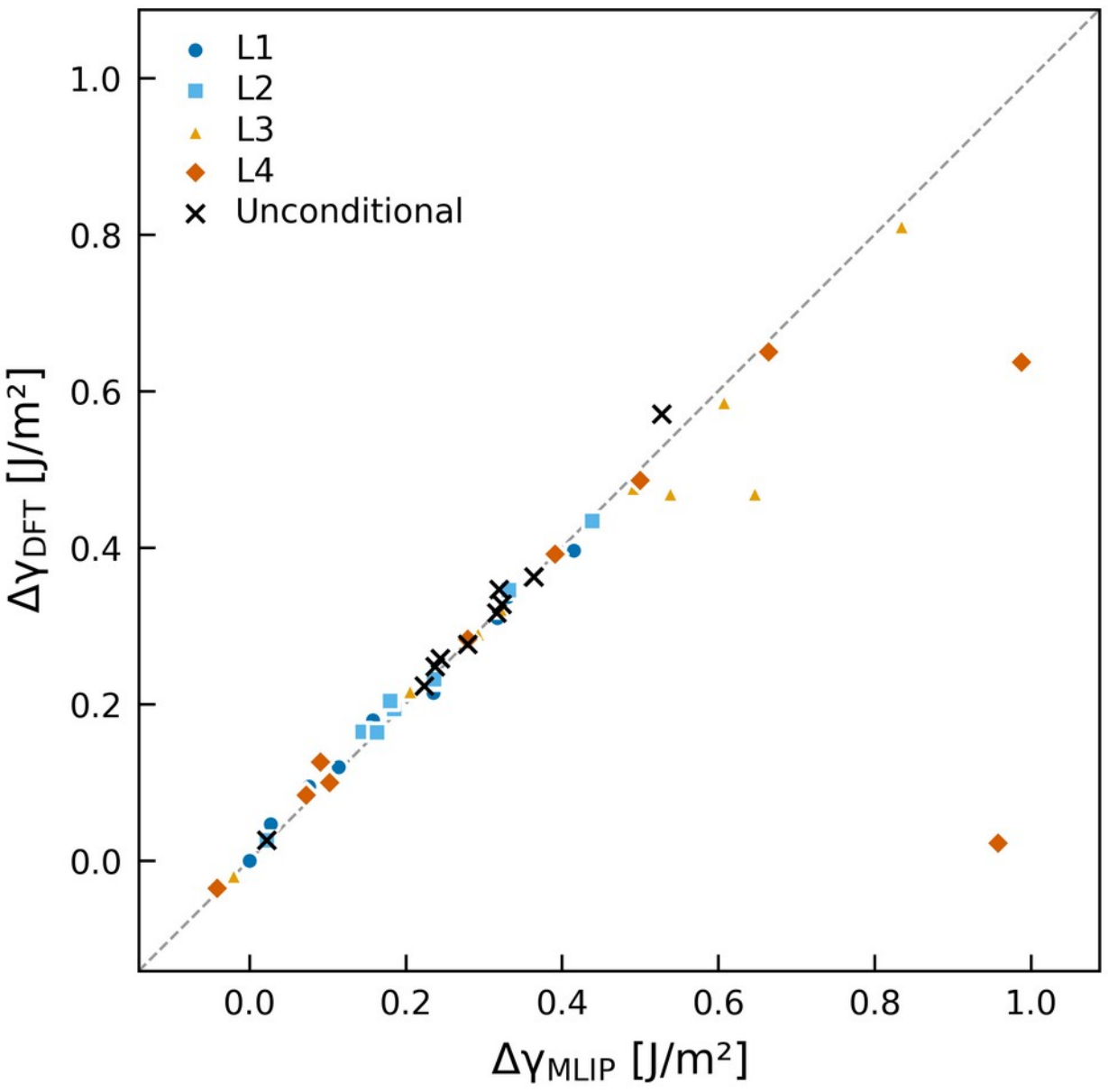

**Fig. 6.** $\Delta\gamma$ after relaxation with a machine-learned interatomic potential ($\Delta\gamma_{\mathrm{MLIP}}$) versus after relaxation by density functional theory ($\Delta\gamma_{\mathrm{DFT}}$), for 50 generated structures. $\Delta\gamma$ is the change in surface energy relative to the pristine slab. Colors denote the conditions L1 to L4 (four target levels of the surface energy $\gamma$) and unconditional generation. The dashed line is the identity line. The structures are the first ten of each condition from one generation seed other than that of Fig. 4, selected without reference to $\gamma$ (10 per condition).

These checks support, to a degree, evaluating this work with the MLIP $\gamma$. This support is, however, weaker on the high-$\gamma$ side. Among the 50 structures in Fig. 6, the structures that moved substantially on DFT relaxation were 4 structures (maximum displacement > 1 Å; in all four $\Delta\gamma_{DFT}$ is lower than $\Delta\gamma_{MLIP}$). All four were L3 or L4 structures, and two of them matched training configurations. Thus some high-$\gamma$ configurations included in the training data as MLIP minima are not minima in DFT. This is a plausible reason why the ordering of $\Delta\gamma_{DFT}$ across levels was not established. Performing the relaxations of the training data with DFT, or building the training data with an MLIP fine-tuned to the target system on DFT results, is expected to reduce this weakness.

### 3.5 Limitations and outlook

We summarize the limits of the method and future directions in three points. First are the constraints imposed by the cell. Both the training and generated structures were relaxed with the cell shape and the lower atomic layers fixed. The obtained structures are therefore constrained minima that may retain internal stress. In addition, the accessible configurations are limited to those that fit the cell periodicity. The 3×3 cell of the fragment-cell model cannot accommodate the (1×2) reconstruction periodicity. The 2×4 cell of the bulk-fixed model cannot represent reconstructions with longer periods. Relaxations with different slab thicknesses and numbers of fixed layers and extension to larger cells are possible future extensions. Second, the evaluation used the $\gamma$ from a general-purpose MLIP. Surface energies from general-purpose MLIPs have been reported to carry system-dependent errors[53,54]. In this work, the rank agreement between the MLIP and DFT, pooled over all generation conditions, was checked with DFT ($\rho = 0.900$ [0.694, 0.997]). On the high-$\gamma$ side, however, some configurations were not minima in DFT (Sect. 3.4). Third, the range in which the effect of conditioning can be determined depends on the density of the training data. In the bulk-fixed model, unconditional generation also frequently falls in the target windows at L1 and L2, where training structures are abundant. The effect of conditioning could therefore not be determined there. It was confirmed at L3 and L4 on the high-$\gamma$ side, where training structures are sparse. Verification with training data balanced in the number of structures over $\gamma$ is a possible future extension.

## 4. Conclusions

We applied a generative model built for perfect bulk crystals (MatterGen) to vacancies and adatoms on Pt surfaces, with two small changes for surfaces: per-atom labels in the conditioning and diffusion of only the surface side on a fixed bulk. Two model designs, each conditioned on a single energy scalar, were tested. The fragment-cell model (fragment EPA condition) selected facet-specific cell families according to the target value ((111)→(100)→(110)). Although trained only on point-defect slabs, it also generated a Pt(110) structure with the same surface as the (1×3) missing-row reconstruction, which DFT showed to be more stable than the unreconstructed surface. This structure was found by screening with the MLIP, not targeted by the condition. Within a facet, however, the energy did not quantitatively follow the target. The bulk-fixed model ($\gamma$ condition, with only the surface coordinates diffused) reflected the order of the target $\gamma$ as generated (before relaxation). After relaxation, it retrieved structures within the target window at the two upper levels. Most retrieved structures reproduced training configurations, but they also included configurations not used in training. High-$\gamma$ configurations can relax into lower minima. The evaluation used the MLIP $\gamma$ adopted as the condition. These results show that a model for perfect crystals, with small changes, can generate surface defect configurations according to a target energy, and can also produce a known reconstruction absent from the training data. Because the base model and its fine-tuning tools are openly available, this route requires no surface-specific model to be designed from scratch. Combined with DFT-refined training data and larger cells, this approach may help collect candidates for metastable surface structures relevant to catalysis at a target energy.

## Data availability

The data that support the findings of this study are openly available on Zenodo at https://doi.org/10.5281/zenodo.24680690. For both models, the deposit contains the training sets and the fine-tuned checkpoints used in this work. It also contains the generated and relaxed structures with their energies and configuration labels, and the random seeds and model configurations. In addition, it contains the VASP input files, final structures, and energies. The modified MatterGen source code used for fine-tuning and generation and the scripts that produce the figures and the values reported in the text are available on GitHub at https://github.com/nmdl-mizo/mattergen-surface. Data are released under the Creative Commons Attribution 4.0 license and code under the MIT license, with the original MatterGen license notice. The VASP pseudopotential files (POTCAR) are not redistributed under their license terms. The pretrained MatterGen weights and the MACE-MH-1 potential are available from their original distributors.

## Acknowledgments

This work was supported by the MEXT Supporting Pioneering Research through AI for 1,000 Discovery challenges Program (SPReAD), Japan, Grant Number JPMXP1726265519. It was also supported by JST ACT-X, Japan, Grant Number

JPMJAX24DB. It was further supported by JST BOOST, Japan, Grant Number JPMJBS2418, and by JSPS KAKENHI Grant Numbers JP25K24645, JP26K01205, and JP26K22608. Some computations were carried out using the computer resource offered by the Research Institute for Information Technology, Kyushu University. The authors declare no conflicts of interest.

During the preparation of this work, the authors used Claude (Anthropic) to edit the manuscript text and to write computer code for data processing and analysis. The authors reviewed and verified all AI-assisted outputs and take full responsibility for the content of the publication. No AI tool is listed as an author.

# Supplementary data for: Energy-conditioned generation of Pt surface structures with a crystal diffusion model

## S1. Per-seed counts of in-window structures in the bulk-fixed model

**Table S1.** Number of structures inside the target window (within $\pm 0.10$ J/m$^2$ of the target $\gamma$) for each seed. Level $k$ is the target level L$k$ ($k = 1$ to 4). Each cell gives the number of all in-window structures, followed by the number of those not used in training (Sect. S6 and Fig. S2). The unconditional arm is judged against the target of level $k$. Each conditioned arm has 128 requested structures. Each unconditional arm has 128 for generation seeds 45 to 54 and 64 for the other seeds. Structures that failed the geometry check were counted as outside the window.

| Train seed | Gen. seed | Level k | Conditioned | Unconditional |
| --- | --- | --- | --- | --- |
| 42 | 42 | 1 | 58 / 15 | 31 / 8 |
| | 42 | 2 | 25 / 9 | 18 / 4 |
| | 42 | 3 | 27 / 8 | 2 / 2 |
| | 42 | 4 | 21 / 5 | 0 / 0 |
| | 43 | 3 | 28 / 13 | 3 / 1 |
| | 43 | 4 | 18 / 6 | 0 / 0 |
| | 44 | 3 | 19 / 7 | 3 / 1 |
| | 44 | 4 | 24 / 3 | 1 / 0 |
| | 45 | 3 | 34 / 13 | 6 / 3 |
| | 45 | 4 | 17 / 5 | 1 / 0 |
| | 46 | 3 | 27 / 10 | 9 / 5 |
| | 46 | 4 | 22 / 9 | 4 / 1 |
| | 47 | 3 | 33 / 13 | 11 / 8 |
| | 47 | 4 | 21 / 9 | 3 / 2 |
| | 48 | 3 | 28 / 4 | 6 / 0 |
| | 48 | 4 | 22 / 2 | 0 / 0 |
| | 49 | 3 | 29 / 15 | 13 / 6 |
| | 49 | 4 | 20 / 7 | 2 / 1 |
| | 50 | 3 | 28 / 11 | 8 / 3 |
| | 50 | 4 | 26 / 10 | 2 / 0 |
| | 51 | 3 | 30 / 11 | 12 / 6 |
| | 51 | 4 | 20 / 6 | 2 / 0 |
| | 52 | 3 | 22 / 10 | 8 / 3 |

| Train seed | Gen. seed | Level k | Conditioned | Unconditional |
|---|---|---|---|---|
| | 52 | 4 | 21 / 3 | 1 / 0 |
| | 53 | 3 | 27 / 14 | 6 / 2 |
| | 53 | 4 | 34 / 15 | 3 / 1 |
| | 54 | 3 | 26 / 6 | 13 / 9 |
| | 54 | 4 | 27 / 7 | 1 / 0 |
| 43 | 42 | 1 | 67 / 16 | 23 / 3 |
| | 42 | 2 | 29 / 10 | 17 / 6 |
| | 42 | 3 | 22 / 7 | 8 / 4 |
| | 42 | 4 | 18 / 4 | 0 / 0 |
| 44 | 42 | 1 | 67 / 26 | 28 / 6 |
| | 42 | 2 | 30 / 16 | 17 / 5 |
| | 42 | 3 | 36 / 15 | 5 / 1 |
| | 42 | 4 | 26 / 9 | 0 / 0 |

# S2. Fragment EPA tracking in the fragment-cell model

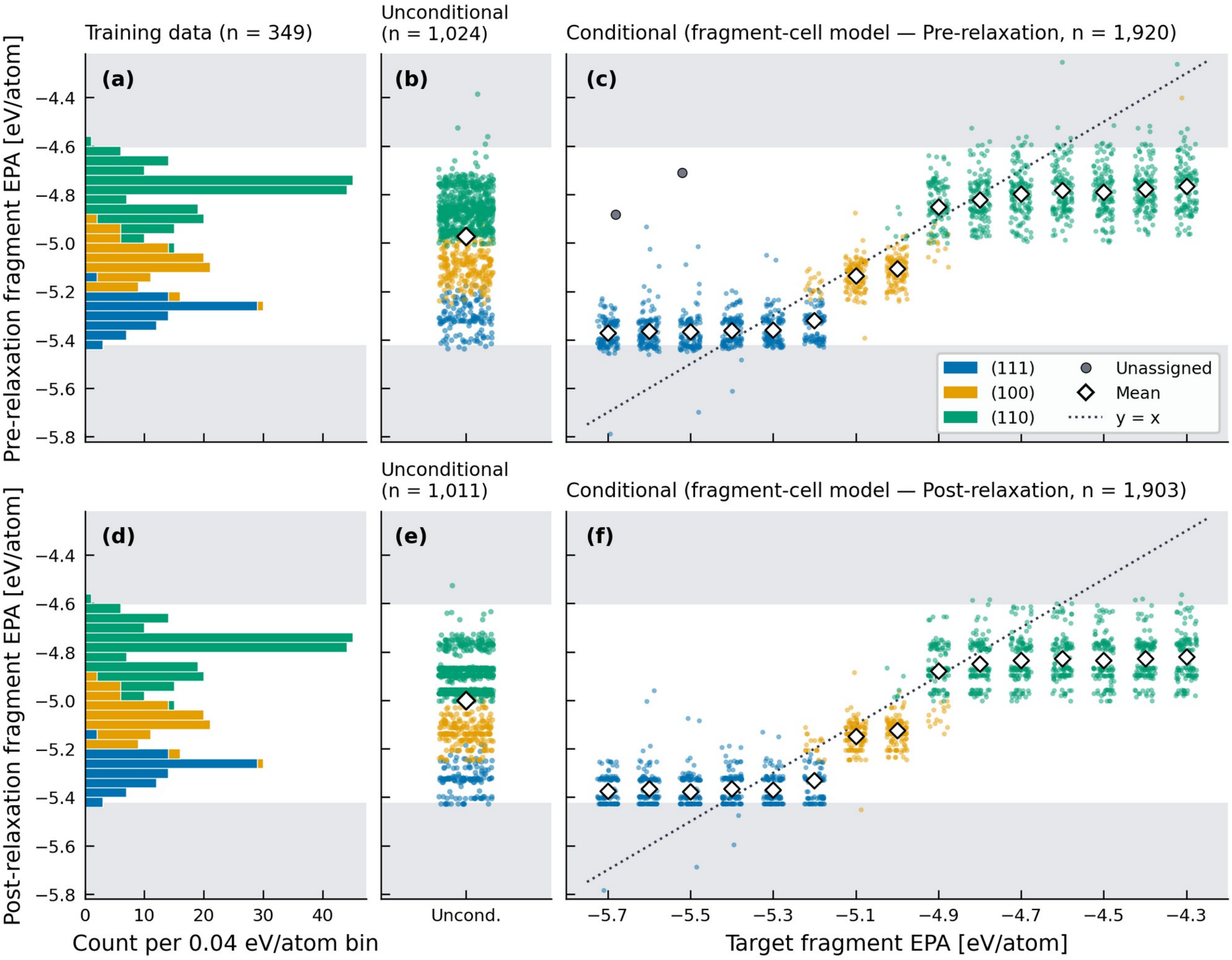

**Figure S1.** Fragment EPA distributions of the fragment-cell model, colored by facet ((111), (100), and (110)). (a) to (c) show the as-generated structures, and (d) to (f) show the structures after slab completion and relaxation with a machine-learned interatomic potential (MLIP). (a), (d) Training data (349 structures). (b), (e) Unconditional generation ($w = 0$, 1,024 requests, 1,011 structures after relaxation). (c), (f) Conditional generation at 15 target fragment EPA values (−5.7 to −4.3 eV/atom). The conditional generation had 1,920 requests and 1,903 structures after relaxation. In (c), two requests that could not be assigned to a facet are shown in gray. They are among the excluded structures (17 of 1,920) described in Sect. 2.3. Diamonds mark the mean, the dotted line is $y = x$, and gray bands lie outside the training range.

# S3. DFT conditions

**Table S2.** Settings in the input file (INCAR) of the Vienna Ab initio Simulation Package (VASP). The settings are for the (1×3) calculation in the 3×3 cell and for one calculation of the 2×4 series. The 2×4 example is one structure (generation seed 43, target level L1, generation index 0). A key absent from an INCAR is marked not set.

| INCAR key | 3×3 series | 2×4 series |
| --- | --- | --- |
| ENCUT | 450 | 450 |
| ISMEAR | 1 | 1 |
| SIGMA | 0.2 | 0.2 |
| EDIFF | 1e-06 | 1E-6 |
| EDIFFG | -0.02 | -0.02 |
| IBRION | 2 | 2 |
| NSW | 200 | 200 |
| ISIF | 2 | 2 |
| PREC | Accurate | Accurate |
| ALGO | Normal | Normal |
| LREAL | Auto | Auto |
| ISPIN | 1 | 1 |
| NELM | 200 | 200 |
| LWAVE | .FALSE. | .FALSE. |
| LCHARG | .FALSE. | .FALSE. |
| NCORE | 4 | not set |
| LASPH | not set | .TRUE. |
| LMAXMIX | not set | 4 |
| AMIX | not set | 0.1 |
| BMIX | not set | 0.01 |
| NPAR | not set | 4 |
| ISYM | not set | 0 |

# S4. $\Delta\gamma$ of the generated candidates and the (1×3) structure in the 3×3 cell of the fragment-cell model

After the bottommost layer (nine atoms) was removed, the most stable generated structure matched the idealized (1×3) structure with StructureMatcher in pymatgen. The tolerances were ltol = 0.2, stol = 0.1, and angle tolerance 5°, with no primitive reduction or scaling. The site tolerance is larger than in the main text (stol = 0.025) because the two structures did not match at 0.025. The atomic displacements were 0.04 Å root-mean-square (rms) and at most 0.11 Å.

**Table S3.** $\Delta\gamma$ of the four candidates selected by a machine-learned interatomic potential (MLIP) and of the idealized (1×3) missing-row structure. $\Delta\gamma$ is the change in surface energy relative to the pristine slab of the 3×3 Pt(110) cell. The table gives the MLIP value and the value after relaxation by density functional theory (DFT). All values use the same 3×3 cell and DFT settings, with the lower five layers fixed. Each generated structure is identified by its target fragment EPA and its MLIP rank. The target fragment EPA is the surface-fragment energy per atom given as the condition. The MLIP rank is the order of $\Delta\gamma_{MLIP}$ among the conditioned-generation structures, from low to high. The values are plotted in Fig. 3(a) of the main text.

| Structure | $\Delta\gamma_{MLIP}$ (J/$m^2$) | $\Delta\gamma_{DFT}$ (J/$m^2$) |
| --- | --- | --- |
| Pristine | 0 (reference) | 0 (reference) |
| Generated (−4.8 eV/atom, rank 1) | −0.117 | −0.059 |
| Generated (−4.3 eV/atom, rank 2) | −0.072 | −0.036 |
| Generated (−4.9 eV/atom, rank 3) | −0.069 | −0.035 |
| Generated (−4.6 eV/atom, rank 4) | −0.016 | +0.047 |
| Idealized (1×3) missing-row structure | — | −0.053 |

# S5. Sensitivity to the half-width of the target window in the bulk-fixed model

**Table S4.** Overall in-window fraction of the conditioned and unconditional arms at level k for three half-widths a of the target window. The conditioned arm uses the target condition, and the unconditional arm does not. Level k is the target level Lk of the surface energy $\gamma$. The data are from the ten generation seeds (training seed 42, generation seeds 45–54). The main text uses a half-width of ±0.10 $J/m^2$. For each half-width and level, the last column gives the mean of the per-seed difference $d_s$ and its seed-cluster bootstrap 95% interval. For all half-widths and levels, $d_s$ was positive in all ten seeds.

| Level k | Half-width a ($J/m^2$) | Cond. x/n | Unconditional x/n | Mean $d_s$ [95% interval] |
| --- | --- | --- | --- | --- |
| 3 | 0.05 | 189/1,280 | 61/1,280 | +0.100 [0.084, 0.116] |
| | 0.10 | 284/1,280 | 92/1,280 | +0.150 [0.130, 0.170] |
| | 0.15 | 382/1,280 | 135/1,280 | +0.193 [0.172, 0.210] |
| 4 | 0.05 | 98/1,280 | 6/1,280 | +0.072 [0.062, 0.080] |
| | 0.10 | 230/1,280 | 19/1,280 | +0.165 [0.145, 0.188] |
| | 0.15 | 335/1,280 | 25/1,280 | +0.242 [0.227, 0.259] |

# S6. Classification of configurations and structures that could not be assigned in the bulk-fixed model

Configurations were classified by their surface-site occupancy. A site lattice was built from the relaxed pristine Pt(110) 2×4 slab. It consisted of the ideal positions of the three movable layers (eight per layer). It also had four kinds of adsorption sites above the top layer (hollow, bridge along x, bridge along y, and top, with eight each), 56 sites in total. Every atom other than the fixed lower four layers was assigned to the nearest site by the three-dimensional distance under periodic boundary conditions. A structure with any atom farther than 0.6 Å from every site was labeled unassignable. The configuration is the set of empty ideal sites (vacancies) and occupied adsorption sites (adatoms). It was reduced over in-plane translations and mirror reflections (32 operations) to its lexicographically smallest representation. Two structures shared a configuration when these keys coincided. An unassignable structure inside a target window was instead compared with all training, validation, and test structures with the same number of atoms by StructureMatcher (ltol = 0.2, stol = 0.025, angle tolerance 5°). No primitive reduction, scaling, or supercell was used. The structure was classified by the splits it matched. Within a bar of Fig. 5, two structures were taken as the same configuration when their keys coincided or, for an unassignable structure, when StructureMatcher matched them. Fig. S2 summarizes the classification, and Table S5 gives the counts per arm. If all unassignable structures are instead counted as outside the window, the differences in the in-window fraction of configurations not used in training are +0.040 [0.024, 0.056] for L3 and +0.052 [0.039, 0.066] for L4.

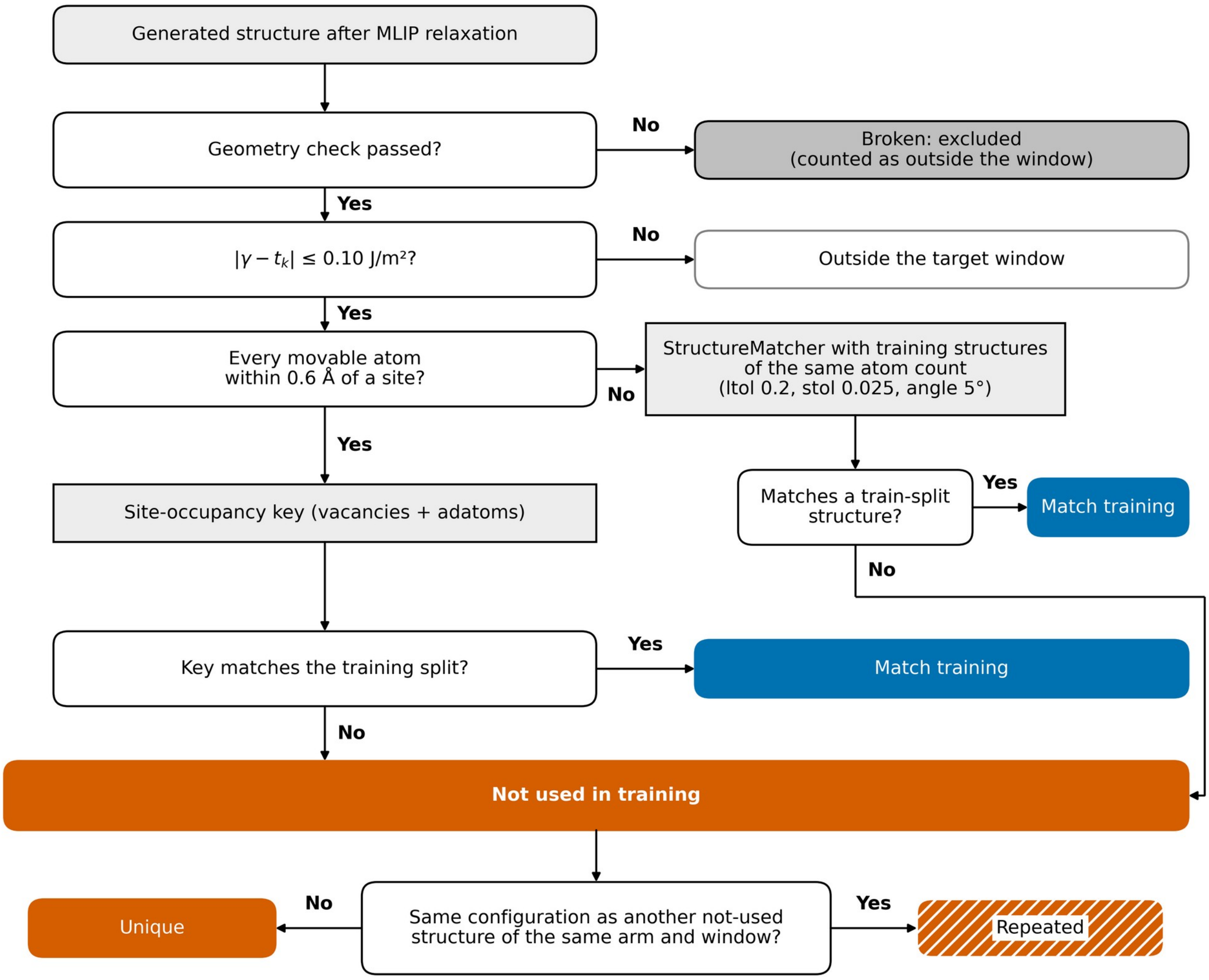

**Figure S2.** Classification of the generated structures of the bulk-fixed model used in Sect. 3.3 and Fig. 5 of the main text. Each structure after MLIP relaxation is checked for geometry and for the target window. It is then assigned to the site lattice and classified by its site-occupancy key. A structure that cannot be assigned is classified by StructureMatcher against the training structures with the same number of atoms. Structures that fail the geometry check are counted as outside the window. A structure that matches a train-split configuration is counted as matching a training configuration, including configurations shared by the training and test splits. Configurations not used in training are further divided into repeated ones and unique ones. Repeated configurations appear more than once in the same arm and window, that is, with the same key or, when an unassignable structure is involved, with a StructureMatcher match. Unique configurations appear only once. The site lattice and the site-occupancy key are defined in the text of Sect. S6.

**Table S5.** Number of generated structures of the bulk-fixed model that match a training configuration and that are not used in training. The arms are the conditioned arms L1 to L4 (target levels of the surface energy $\gamma$) and U (unconditional generation). All is the sum over the arms of a sample. A structure matches training when its site-occupancy key is the same as that of a train-split configuration. This includes the few configurations shared by the training and test splits. Configurations of the validation and test splits, other enumerated configurations, and unenumerated configurations are counted as not used in training. Unassignable structures are those whose atoms could not all be assigned to the site lattice. They are listed separately, because only those inside a target window were classified by StructureMatcher (Fig. 5). No structure failed the geometry check.

| Sample | Arm | Total | Match training | Not used in training | Unassignable |
| --- | --- | --- | --- | --- | --- |
| Generation seeds 45–54 | L3 | 1,280 | 795 | 312 | 173 |
| | L4 | 1,280 | 850 | 385 | 45 |
| | U | 1,280 | 829 | 291 | 160 |
| | All | 3,840 | 2,474 | 988 | 378 |
| Generation seed 42 (Fig. 4) | L1 | 128 | 109 | 17 | 2 |
| | L2 | 128 | 79 | 33 | 16 |
| | L3 | 128 | 86 | 31 | 11 |
| | L4 | 128 | 88 | 35 | 5 |
| | U | 64 | 42 | 16 | 6 |
| | All | 576 | 404 | 132 | 40 |